\documentclass[aps,prl,twocolumn,superscriptaddress,floatfix]{revtex4-2}

\usepackage{amsfonts}
\usepackage{amssymb,amstext,amsmath}
\usepackage{graphicx}
\usepackage{bm}
\usepackage{color}
\usepackage{latexsym}
\usepackage{mathtools}
\usepackage{dsfont}
\usepackage[colorlinks=true, allcolors=blue]{hyperref}
\usepackage{braket}

\usepackage[dvipsnames]{xcolor}

\begin{document}

\title{Destruction of Dynamic Localization by Local Monitoring}

\newcommand{\mpipks}{Max-Planck-Institut f\"ur Physik Komplexer Systeme, 01187 Dresden, Germany}

\author{Ashlin V. Thomas}
\affiliation{School of Physical Sciences, National Institute of Science Education and Research, Jatni 752050, India}
\affiliation{Homi Bhabha National Institute, Training School Complex, Anushaktinagar, Mumbai 400094, India}

\author{Masudul Haque}
\affiliation{Institut f\"ur Theoretische Physik, Technische Universit\"at Dresden, 01062 Dresden, Germany}
\affiliation{\mpipks}

\author{Shovan Dutta}
\email{shovan.dutta@rri.res.in}
\affiliation{Raman Research Institute, Bangalore 560080, India}

\begin{abstract}
Dynamic localization (DL) freezes a particle on a driven lattice by coherent cancellation of hopping amplitudes over a drive cycle. We show that continuously monitoring even one site at DL leads to unbounded but sublogarithmic spreading, with a characteristic flat-top density profile whose edge advances as $\ln t/  \ln \ln t$. Crucially, even though the coherent Floquet Hamiltonian does not select any eigenstates, we show that the no-click propagator selects localized modes at different distances whose lifetimes decide the transport law. This provides a more general framework applicable to both static and driven lattices. We also show that detector clicks and the no-click evolution play dual roles in transport: Under single-site monitoring, clicks reset the particle to the monitored site, opposing transport, while the no-click evolution drives it outward. Under uniform dephasing the roles reverse: clicks are random steps that drive diffusion, whose constant we obtain from the click statistics alone. Our setup can be realized in existing experimental platforms.
\end{abstract}

\maketitle

%%%%%%%%%%%%%%%%%%%%%%%%%%%%%%%%%%%%%%%%%%%%%%%%%%%%%%%%%%%%%%%%%%%%%%%%

\textit{Introduction}|Periodic driving has become a powerful tool to engineer quantum dynamics \cite{Goldman2014,Bukov2015,Holthaus2016,Eckardt2017,Oka2019}. Driving a lattice can renormalize, reverse or even switch off tunneling \cite{DunlapKenkre1986,Lignier2007,Zenesini2009,Grossmann1991,Holthaus1992}. Under a suitably tuned ac drive, a particle hopping on a lattice returns to its initial state after every drive period \cite{DunlapKenkre1986,Holthaus1992,GrifoniHanggi1998}. This dynamic localization (DL) has been observed in semiconductor superlattices \cite{Keay1995}, with Bose-Einstein condensates in shaken optical lattices \cite{Lignier2007,Eckardt2009}, and with light in curved waveguide arrays \cite{Longhi2006,Dreisow2008}. What happens to DL when a single site is continuously monitored, as quantum-gas microscopes and focused electron or light beams now allow \cite{Bakr2009,Sherson2010,Gericke2008,Barontini2013,Weitenberg2011,Patil2015}? 
Both the driven Hamiltonian and the single-site monitoring keeps the particle localized at the monitored site, when taken individually \cite{Misra1977,Facchi2008}. Yet the monitoring erases the coherence between the watched site and the rest of the lattice \cite{Gurvitz1997}, disrupting the interference on which DL rests \cite{Tiwari2022}.

In a chain localized by static disorder, even a single monitored site eventually spreads the particle uniformly over the lattice \cite{Gurvitz2000,Lezama2022, Bhakuni2024NoiseInducedAAH,Ott1984,ong2026}. There, the Hamiltonian provides a natural basis of localized eigenstates \cite{Anderson1958,Wannier1960}, which the detector couples through their amplitudes on the monitored site. At DL, the Floquet Hamiltonian vanishes and selects no preferred basis. Hence, the eigenstate picture of the disordered chain has no obvious counterpart, and it is not clear which states govern the monitored dynamics. Whether the particle stays localized and, if not, what transport law it follows has therefore remained open.

\begin{figure}[t]
    \centering
    \includegraphics[width=\linewidth]{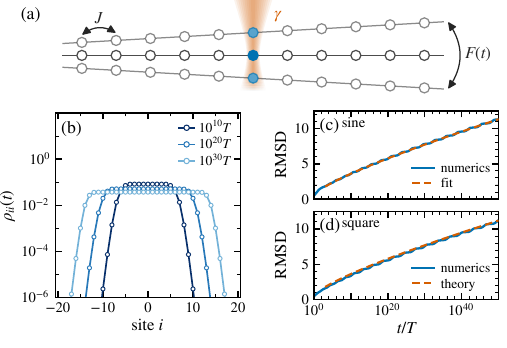}
    \caption{Ultraslow spreading of a particle on an oscillating ring of $L=51$ sites at DL with $\omega = 2J$ and dephasing only at the initial site with rate $\gamma = 0.5J$. (a) A particle hops with amplitude $J$ on a shaken lattice with force $F(t)$ and is monitored at its initial site at rate $\gamma$. (b) Flat-top density profiles for a sine drive ($\xi_0 = j_{0,1}$, first zero of $J_0(z)$) at $t = 10^{10}T$, $10^{20}T$ and $10^{30}T$. (c) Sublogarithmic growth of the root-mean-square displacement (RMSD), fitted with $A \ln t / W(\ln t) + B$ with $A = 0.337$ and $B = 0.244$. (d) RMSD for a square drive ($\Delta = 2\omega$) and the prediction $d/\sqrt{3}$ of Eq.~\eqref{eq:spread}.}
    \label{fig:1}
\end{figure}

Here we show that single-site monitoring suffices to destroy DL, but does so ultraslowly: the density profile develops a flat top whose edge advances sublogarithmically, as $\ln t/\ln\ln t$ (Fig.~\ref{fig:1}). Although the Floquet Hamiltonian vanishes, we show that the no-click Floquet propagator explains the spreading law through its spatially localized eigenmodes and their lifetimes. The construction does not rely on the drive; for a time-independent Hamiltonian it reduces to the standard eigenstate picture as we demonstrate for a static tilt. Exact Lindblad simulations up to $10^{50}$ drive periods confirm these analytical results. Away from DL, we observe a finite-time crossover from sublogarithmic to ballistic spreading.

\begin{figure}[t]
    \centering
    \includegraphics[width=\linewidth]{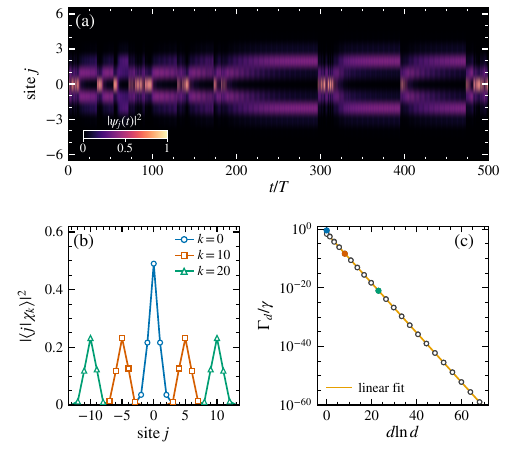}
    \caption{(a) A quantum-jump trajectory at $\gamma = 0.5 J$, dephasing at $j=0$, sine drive DL ($\xi_0 = j_{0,1}$) and $\omega = 2J$. Each click resets the particle to $0$, and the no-click evolution moves it out. (b)-(c) Three representative eigenmodes and decay rates $\Gamma_d$ of the one-cycle no-click propagator $\smash{\hat U_{\mathrm{eff}}(T,0)}$ [Eq. \eqref{eq: no_click_prop}]. The eigenmodes are localized at different distances $d$ from the dephasing site and the corresponding decay rate decreases as $\ln \Gamma_d = -A d \ln d + B, A = 1.95, B = -3.39$ in units of $\gamma$. }
    \label{fig:2}
\end{figure}

We also demonstrate how quantum-jump trajectories provide a lens to understand how localization and decoherence compete, revealing the dual roles of clicks (detection events) and of the evolution between them. Under single-site monitoring, each click resets the particle to the watched site, opposing transport, while the no-click evolution pushes the particle outward (Fig.~\ref{fig:2}). In contrast, dephasing at every site, which is known to give rise to diffusive spreading \cite{DunlapKenkre1988}, reverses the roles: clicks become random steps that drive diffusion, while the no-click evolution at DL merely makes the particle breathe about the last detected site. Using the trajectory picture, we explain the emergence of sublogarithmic spreading for single-site monitoring as well as derive the diffusion constant for uniform dephasing.

\textit{Setup}|We consider a particle on a one-dimensional lattice subjected to a periodic drive $F(t) = F(t+T)$,
\begin{equation}
    \hat{H}(t) = -J \sum_n \left( \ket{n} \bra{n+1} + \text{h.c.} \right) + F(t) \hat{X}
\end{equation}
where $\hat{X} = \sum_n n \ket{n} \bra{n}$ is the position operator and $J$ is the hopping amplitude. Since $\smash{\hat{H}(t)}$ is periodic, its stroboscopic evolution is equivalent to that of a tight-binding Hamiltonian $\hat H_F$ with an effective hopping \cite{DunlapKenkre1986,Eckardt2017}
\begin{equation}
    J_{\rm eff} = \frac{J}{T} \left| \int_0^T \exp \left( i \int_0^t F(t') \ dt'\right) dt\right|.
\end{equation}
Here $\hat H_F$ is called the Floquet Hamiltonian, defined in terms of the unitary one-cycle propagator as $\hat{U}(T,0) = \exp( - i \hat H_F T)$. Tuning the drive such that $J_{\rm eff} =0$ freezes the stroboscopic dynamics, leading to DL in experiments. An initially localized particle undergoes micromotion, spreading to a few sites in between stroboscopic times before returning to the original site. Although our conclusions hold more generally, we present results for two common forms of drive: (i) sine drive with $F(t) = \xi_0 \omega \cos (\omega t)$ and DL occurs when $\xi_0$ is a zero of the Bessel's function $J_0(z)$; (ii) square drive with $F(t) = +\Delta$ for first half cycle and $-\Delta $ for the second and DL occurs at $\Delta = 2n \omega$ where $n$ is any integer.

Coupling to a dephasing environment, the density matrix $\hat{\rho}$ evolves under the Lindblad master equation \cite{Lindblad1976,Gorini1976,BreuerPetruccione2002}
\begin{equation}
    \frac{d \hat \rho}{dt} = \mathcal{L}(t) [\hat \rho] = -i[\hat{H}(t), \hat \rho ] + \sum_j \gamma_j  \left( \hat{P}_j \hat \rho \hat{P}_j  - \frac{1}{2} \{\hat{P}_j ,\hat \rho\} \right) \label{eq: Linblad_general}
\end{equation}
where $\hat P_j = \ket{j} \bra{j}$ is the projector onto the $j$th site and the corresponding term erases the coherence between site $j$  and the rest of the lattice without moving the particle. Our focus is on single-site dephasing  $\gamma_j = \gamma \delta_{j,0}$, which is equivalent to a point-contact detector that monitors the occupation of one site \cite{Gurvitz1997,Gurvitz2000}. At the end we compare with global dephasing $\gamma_j = \gamma$ for all $j$ \cite{DunlapKenkre1988}. 

\textit{Ultraslow spreading}|To numerically determine the eventual fate of the monitored dynamics, we  
construct the exact one-period propagator $\smash{\mathcal{P}=\mathcal{T} \exp \left(\int_0^T \mathcal{L}(t) \ dt \right)}$ \cite{Kohler1997,Schnell2020} on a ring of $L=51$ sites and obtain $\hat \rho(nT) = \mathcal{P}^n \hat \rho(0)$ using 64-digit arithmetic to achieve times up to $t \sim 10^{50} T$ (see Appendix A for details). 

We find that single-site dephasing is sufficient to completely destroy dynamic localization and the particle spreads without bound (Fig.~\ref{fig:1}). The transport is special in two ways. First, the spatial profile is flat topped: the particle is almost equally likely to be found at any site within a distance $d^*(t)$ from the dephasing site and suppressed by orders of magnitude outside [Fig.~\ref{fig:1}(b)]. Second, the spreading is ultraslow: the root-mean-square displacement (RMSD) grows sublogarithmically as $\ln t/W(\ln t)$ [Figs.~\ref{fig:1}(c)-(d)], where $W$ is the Lambert W function defined as the inverse of $f(x) = x e^x$ \cite{Corless1996}. Below we explain the origin of these features using the quantum trajectory picture of Lindblad dynamics \cite{Dalibard1992,Dum1992,Wiseman1996,WisemanMilburn2009}.

\textit{Trajectory picture}|Equation~\eqref{eq: Linblad_general} can be unraveled into quantum trajectories with a direct measurement interpretation \cite{Plenio1998,Daley2014,Dutta2025}. Detectors continuously monitor the sites with $\gamma_j\neq0$. A click at site $j$ occurs at the rate $\gamma_j|\langle j|\psi\rangle|^2$ and collapses the particle onto that site \cite{WisemanMilburn2009,Nagourney1986,Sauter1986,Bergquist1986,Gleyzes2007}. Between clicks, the particle evolves under the non-Hermitian Hamiltonian $\hat H_{\mathrm{eff}}(t)=\hat H(t)-\frac i2\sum_j\gamma_j\hat P_j$. Averaging over trajectories recovers $\hat\rho(t)$ \cite{Dalibard1992}, while each trajectory resolves the individual measurement events.
For single-site dephasing, $\gamma_j=\gamma\delta_{j,0}$, every click resets the particle to $|0\rangle$ \cite{Gurvitz2000,Hegerfeldt1993}. As a result, clicks localize particle rather than spreading it. Any outward motion must therefore happen between clicks, where not detecting the particle at site $0$  drains the amplitude $\langle0|\psi\rangle$ and pushes the renormalized wave function outward \cite{Dicke1981,Porrati1987}. In a single trajectory [Fig.~\ref{fig:2}(a)], the wave packet leaves site $0$ and splits into lobes at $\pm1$, then spreads to $\pm2,\dots$ until the next click resets it to $|0\rangle$.

This picture already gives a heuristic estimate of the sublogarithmic spreading in the no-click evolution. For a wave packet executing micromotion at a distance $d$, the average weight at the monitored site is $p(d)\propto1/(d!)^2$ (Appendix B). Therefore, it should be detected on a timescale of $t(d)\sim 1/[\gamma p(d)]$. However, the no-click evolution imposes the condition of no detection event. Thus, in order to be consistent with detection probabilities, the wave packet must move farther than $d$ for times beyond $t(d)$. This gives the spreading relation 
\begin{equation}
    d(t)\simeq\frac{\ln t}{2W\big(\tfrac12\ln t\big)}\simeq\frac{\ln t}{2\ln\ln t}.
    \label{eq:spread}
\end{equation}
In the next section, we show that this holds true even in the presence of clicks, as found numerically in Fig.~\ref{fig:1}.

\textit{No-click Floquet Propagator}|As the spreading arises from no-click evolution, it is instructive to study the evolution under $\hat{H}_{\mathrm{eff}}(t)$. Since $\hat H_{\mathrm{eff}}(t)$ is time periodic, we can find the one-cycle no-click propagator as
\begin{equation}
    \hat{U}_{\mathrm{eff}} \equiv \hat{U}_{\mathrm{eff}}(T,0) = \mathcal{T} \exp \left(-i \int_0^T \hat H_{\mathrm{eff}}(t) \ dt \right).
    \label{eq: no_click_prop}
\end{equation}
In the absence of dephasing at DL, $\hat{U}_{\mathrm{eff}}(T,0) = \exp (-i  \hat H_{F}  T ) = \hat{\mathbf{1}}$ leaves all states degenerate and doesn't select any eigenbasis. As a result, the local monitoring, however weak, must decide the eigenstates of $\hat{U}_{\rm eff}$. We derive this basis analytically for a square drive and show that the same features hold for sine drive numerically. 

At DL, we expand $\hat U_{\rm eff}$ to first order in $\gamma$
\begin{equation}
    \hat U_{\rm eff}\simeq \hat{\mathbf 1}-\frac{\gamma T}{2} \bar{\hat \rho} \ ; \  \bar{\hat \rho} = \frac{1}{T}\int_0^T\hat U^\dagger(t,0)\ket0\bra0\hat U(t,0)\,dt,
    \label{eq:first_order_Ueff}
\end{equation}
where $\hat U(t,0)$ is the propagator under $\hat{H}(t)$ and $\bar{\hat\rho}$ is the average density matrix at the end of a period of a particle released from site $0$ at a uniformly random time $t \in [0,T]$. This is because at DL, $\hat U^\dagger(t,0)\ket0=\hat U(T,t)\ket0$. For the square drive (Appendix C),
\begin{equation}
    \bar{\hat{\rho}} \simeq \frac{1}{2}\sum_mJ_m^2(x)\big(\ket{m,+}\bra{m,+}+\ket{m,-}\bra{m,-}\big),
    \label{eq:Ueff_square}
\end{equation}
where $x=2J/\Delta$ and $\ket{m,\pm}$ is the Wannier-Stark state of the tilt $\pm\Delta$, localized at site $m$. The detector sees such a state only through its Bessel tail, whose weight on site $0$ falls off as $J_m^2(x)\simeq(x/2)^{2|m|}/(|m|!)^2$. Consequently, the matrix elements of $\bar{\hat \rho }$ between sites $j$ and $k$ scale as $x^{|j|+|k|}$, and each step away from the detector makes a state less visible to it by a factor $\sim x^2/4m^2$.

This separation of time scales allows us to construct a hierarchy of eigenstates $\ket{\chi_k}$ of $\bar{\hat\rho}$, with eigenvalues $q_k \in [0,1]$, shell by shell from the detector outward. These are also eigenstates of $\hat U_{\rm eff}$ with eigenvalues $\simeq1-\Gamma_k T$ with $\Gamma_k = \gamma q_k / 2$. The most visible state is the monitored site itself, $\ket{\chi_0}\simeq\ket0$ with $q_0 \sim O(1)$, which decays at the rate $\Gamma_0\simeq\gamma/2$. In the orthogonal subspace, the sites $\pm1$ dominate and form a symmetric and an antisymmetric mode, $(\ket1\pm\ket{-1})/\sqrt2$, which decay at rates $\gamma x^2/8$ and $3\gamma x^2/8$. Removing these and repeating the construction in the remaining subspace gives a pair of modes at $\pm2$ with rates of order $\gamma x^4$, and so on. The spectrum thus consists of one mode on the monitored site and a mirror-conjugate pair at every distance $d$ to leading order in $x=2J/\Delta$ (see Appendix D for details),
\begin{equation}
    \ket{\chi_{d,\pm}}\simeq\frac{\ket d\pm\ket{-d}}{\sqrt2},\qquad
    \Gamma_{d,\pm}\sim\frac\gamma2\,\frac{(x/2)^{2d}}{(d!)^2} \, .
    \label{eq:spectrum}
\end{equation} 
Hence $\ln\Gamma_d\simeq-2d\ln d$ for $d \gg 1$: the lifetime of a mode grows superexponentially with its distance from the detector. Exact numerics for the sine drive, which make no weak-dephasing approximation, show the same spectral structure [Figs.~\ref{fig:2}(b-c)]. The one-cycle propagator starting at a drive phase $s$, $\hat U_{\rm eff}(T+s,s)$, has the same eigenvalues and dressed eigenstates $\ket{\chi_k^s} \simeq\hat U(s,0)\ket{\chi_k}$, which are also localized at a distance $k$ (Appendix D).

\textit{Flat-top profile and spreading law}|Using this spectral structure of $\hat U_{\rm eff}$, we can explain the flat-top density profile and the ultraslow spreading. Following a reset to site $0$ at drive phase $s$, the occupation at a distance $k$ varies as $|c_k^s|^2 e^{-2 \Gamma_k \tau}$ up to normalization, where $c_k^s = \langle \chi_k^s | 0 \rangle$ and $\tau$ denotes the time elapsed without a further click. As both $|c_k^s|^2$ and $\Gamma_k$ fall off superexponentially with $k$, the particle is almost entirely localized at a distance $k$ over the time interval $\tau_{k-1} \lesssim \tau \lesssim \tau_k$ where $\tau_k \coloneqq 1/(2\Gamma_k)$ [see Fig.~\ref{fig:2}(a)]. This duration $\tau_k - \tau_{k-1} \approx \tau_k$ grows rapidly with $k$. On the other hand, the fraction of trajectories that live this long without a detection event is the norm $f_k^s \approx \sum_{l \geq k} |c_l^s|^2 \approx |c_k^s|^2$, which falls rapidly with $k$ (see plot in Appendix D). For a given observation time $t$, the trajectory-averaged occupation at distance $k$ is therefore
\begin{equation}
    p_k(t) \approx \int_{\tau_{k-1}}^{\tau_k} {\rm d}\tau \, r(t-\tau) \, \left[ \frac1T \int_0^T {\rm d}s \, |c_k^s|^2 \right] ,
\end{equation}
where $r(t) = \gamma p_0(t)$ is the average jump rate at time $t$. Using $\ket{\chi_k^s} \simeq\hat U(s,0)\ket{\chi_k}$ and Eq.~\eqref{eq:first_order_Ueff}, the time average inside the brackets evaluates to $\braket{\chi_k | \bar{\hat \rho} | \chi_k} = q_k$. Additionally, for $\tau_k \ll t$, one can replace $r(t-\tau) \approx r(t)$ in the integral, yielding $p_k(t) \approx r(t) q_k/(2\Gamma_k) = p_0(t)$, which explains the flat top. The edge $d$ lies where $\tau_d \simeq t$. Using $\ln\Gamma_d\simeq-2d\ln d$ [Eq.~\eqref{eq:spectrum}] gives the same estimate as in Eq.~\eqref{eq:spread}, i.e., the no-click trajectories form the edge of the average density profile. Such a flat-top profile has RMSD $d/\sqrt3$, which matches the numerical results in Fig.~\ref{fig:1}(d).

\begin{figure}[t]
    \centering
    \includegraphics[width=\linewidth]{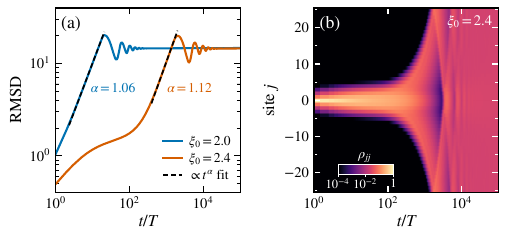}
    \caption{(a) RMSD versus time for $\xi_0 = 2.0$ ($J_{\mathrm{eff}} = 0.22J$) and $\xi_0 = 2.4$ ($J_{\mathrm{eff}} = 0.0025J$), away from DL ($L = 51, \gamma = 0.5 J, \omega = 2J$ and dephasing at $j=0$). The particle spreads ballistically, as shown by the power-law fits, until it reaches the far side of the ring and then settles at the steady state value. (b) Evolution of the density profile for $\xi_0 = 2.4$.}
    \label{fig:3}
\end{figure}

\textit{Away from DL}|When $J_{\rm eff}\neq0$, the particle can spread ballistically with this
effective hopping, as on a tight-binding lattice with single-site dephasing \cite{Froml2019}. We confirm this by
integrating Eq.~\eqref{eq: Linblad_general} away from dynamic localization. At $\xi_0=2.0$, the RMSD
grows linearly, until the particle reaches the far side of the ring and relaxes to the uniform state $\hat{\mathbf 1}/L$
[Fig. \ref{fig:3}(a)]. This acceleration away from DL can be understood in the trajectory picture.
Unlike at DL, the coherent part of the no-click evolution now contains a stroboscopic hopping
$J_{\rm eff}\neq0$, so between clicks the particle spreads ballistically. This fast spreading depletes
the amplitude at site $0$ and thereby lowers the click rate, so resets become rarer and the spreading
persists. Closer to DL ($\xi_0=2.4$ in Fig. \ref{fig:3}), the sublogarithmic spreading gives way to ballistic spreading after an initial transient.

\begin{figure}[t]
    \centering
    \includegraphics[width=\linewidth]{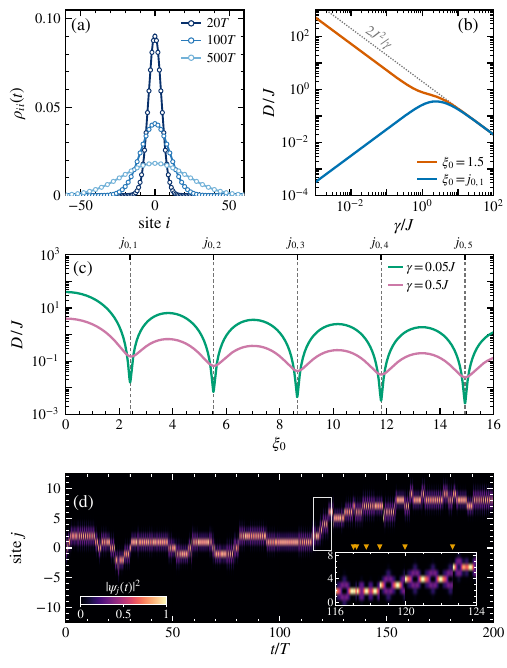}
    \caption{(a) Evolution of the density profile at DL with dephasing on all sites ($L=201, \xi_0 = j_{0,1}, \omega =2J$). The open symbols are obtained by numerically integrating Eq. \eqref{eq: Linblad_general} with $\gamma_j = \gamma = 0.5J$ and the curves are Gaussians of zero mean and variance $2Dt$ with the predicted diffusion constant $D$ of Eq. \eqref{eq:D_global}. (b) $D$ versus dephasing rate at DL and away from DL: the dotted line is the Zeno limit $2J^2/ \gamma$. (c)  $D$ versus $\xi_0$: dashed lines mark the zeros of $J_0(z)$ where the $D$ attains minima. (d) A quantum-jump trajectory at $\gamma = 0.2 J$. The particle breaths around the site where it was last found and moves farther due to clicks.}
    \label{fig:4}
\end{figure}

\textit{Contrast with uniform dephasing}---Having seen that single-site dephasing drives the spreading
through the no-click evolution, we now turn to uniform dephasing, $\gamma_j=\gamma$ for all $j$. Here, the particle spreads diffusively for any drive amplitude \cite{DunlapKenkre1988,Hartmann1997}
with Gaussian profiles [Fig. \ref{fig:4}(a)]. The mechanism, however, is entirely different. Now
$\hat H_{\rm eff}(t)=\hat H(t)-\tfrac i2\gamma\hat{\mathbf 1}$ differs from $\hat H(t)$ only by a constant
imaginary shift, which damps the norm but leaves the normalized state unchanged: between clicks the
particle evolves coherently. At DL this evolution localizes the particle stroboscopically
and any spreading must come from the clicks themselves. During the micromotion the wave packet spreads
over a few sites, and a click may occur on a displaced site. The micromotion then resumes about that
site, and subsequent clicks carry the particle farther [Fig.~\ref{fig:4}(d)]. The clicks thus drive
a random walk, while the no-click evolution only produces micromotion about the last detected site.

This picture yields the diffusion constant for arbitrary periodic drives. As the click rate
$\gamma\sum_j|\langle j|\psi\rangle|^2=\gamma$ does not depend on the state, clicks form a Poisson process
of rate $\gamma$. If a click finds the particle at site $j_0$ at time $s$, the next click, a time $\tau$
later, finds it displaced by $\Delta n$ with probability (Appendix E)
\begin{equation}
P(\Delta n\,|\,s,\tau)=J_{\Delta n}^2\big(2J\,|Z(s+\tau,s)|\big),
\label{eq:step}
\end{equation}
where $Z(t_2,t_1)=\int_{t_1}^{t_2}e^{i\mu(t')}dt'$, with $\mu(t)=\int_0^tF(t')\,dt'$, encodes the coherent motion under the drive.
Due to translational invariance, the steps are uncorrelated with zero mean and variance $\langle\Delta n^2\rangle=2J^2|Z|^2$.
Since it is a Poisson process, $\gamma t$ clicks occur on average within time $t$ and the total
mean squared
displacement is $\gamma t\,\overline{\langle\Delta n^2\rangle}$, where $\overline{\langle\Delta n^2\rangle}$ is the average spread between two successive clicks. This gives the diffusion constant
\begin{equation}
D=(\gamma/2)\,\overline{\langle\Delta n^2\rangle}=\gamma J^2\,\overline{|Z(s+\tau,s)|^2} \, .
\end{equation}
Carrying out the averages over $\tau$ and $s$ with the Fourier series $e^{i\mu(t)}=\sum_mc_me^{im\omega t}$ gives (Appendix E)
\begin{equation}
D=2J^2\gamma\sum_{m=-\infty}^{\infty}\frac{|c_m|^2}{\gamma^2+m^2\omega^2}.
\label{eq:D_global}
\end{equation}
For the sine drive, $c_m=J_m(\xi_0)$, and Eq.~\eqref{eq:D_global} reproduces the result that Dunlap and Kenkre obtained by solving the master equation \cite{DunlapKenkre1988}. Here, it follows from the click statistics alone for any drive.

For $\gamma\ll\omega$ the $m=0$ term dominates unless $c_0 = 0$ (DL), which gives $D\simeq2J_{\rm eff}^2/\gamma$, so
dephasing hinders transport; in contrast, at DL, $D\propto\gamma$, so dephasing now enables transport
[Fig.~\ref{fig:4}(b)]. Conversely, for $\gamma\gg\omega$, $D\to2J^2/\gamma$ for any drive, as frequent clicks pin the
particle in a quantum Zeno effect. The DL points survive only as minima of $D$ as a function of $\xi_0$ [Fig.~\ref{fig:4}(c)].

\textit{Discussion}|We have shown that dephasing at a single site is sufficient to completely destroy DL, through an exceptionally slow transport. Unlike the diffusion induced by uniform dephasing, the particle develops a flat-top density profile whose edge advances sublogarithmically, as $d(t)\simeq \ln t/[2W(\frac{1}{2}\ln t)]$. The origin of this ultraslow transport lies in the spectral structure of the non-Hermitian no-click Floquet propagator. Its eigenmodes are localized at increasing distances from the monitored site, with decay rates that decrease superexponentially. Combined with the click statistics, this explains the flat top and the slowly advancing edge.

This framework is more general than those developed for dephasing in statically localized lattices, since it can be applied to dephased lattices regardless of whether the localization is static or dynamic and whether or not localized energy eigenstates exist. In statically localized lattices, transport is described as incoherent hopping between localized energy eigenstates, which the dephasing or the detector couples \cite{Moix2013, Lezama2022, Bhakuni2024NoiseInducedAAH, Gopalakrishnan2017,Gurvitz2000,ong2026}. In this case, the no-click modes are the same energy eigenstates and our description reduces to hopping between them. Appendix F shows this for a monitored Stark ladder where the no-click modes are the Wannier-Stark states, for which the same flat-top spreading, Eq.~\eqref{eq:spread}, follows.

Our comparison with uniform dephasing highlights how strongly the spatial structure of the environment affects the fate of DL. In case of single-site dephasing, clicks reset the particle to the monitored site and oppose transport, whereas the no-click evolution drives it outward. For uniform dephasing, the no-click evolution doesn't spread the normalized state, while detector clicks act as random steps that drive diffusion. 
We derive the diffusion constant directly from the click statistics for arbitrary drive without ever solving the master equation.  
Away from DL, even a small residual effective hopping restores ballistic spreading under single-site dephasing.

Our predictions may be tested experimentally. DL has been realized in shaken optical lattices \cite{Lignier2007,Eckardt2009}, and Bloch oscillations have been imaged with single-site resolution \cite{Preiss2015}. Photon scattering under continuous cooling acts as a tunable measurement of atomic position \cite{Patil2015}. Focused onto one site, as in single-site addressing \cite{Weitenberg2011,Bakr2009}, such a measurement would realize our model. The challenge lies in the timescales. Resolving the flat top and its ultraslow front will require the particle to remain coherent under continuous monitoring of a single site for many decades in time, which is a demanding goal for current experiments.

One of our key messages is that trajectory unravelings provide a particularly transparent and bottom-up approach to understand the spreading. However, the unraveling of a given master equation into trajectories is not unique \cite{Carmichael1993, WisemanMilburn2009}. Thus, it would be instructive to examine the dynamics in other unravelings such as quantum state diffusion \cite{Gisin1992}. It would also be valuable to explore periodic or time-dependent monitoring \cite{Dhar2015}, which may give rise to controllable spreading.

\bibliography{refs}

\twocolumngrid

\onecolumngrid
\vspace{1em}
\begin{center}
    \textbf{End Matter}
\end{center}
\vspace{1em}
\twocolumngrid

\appendix

\textit{Appendix A: Numerical computation}|We work in the rotating frame, $\hat\rho'=e^{i\mu(t)\hat X}\hat\rho\,e^{-i\mu(t)\hat X}$ with $\mu(t)=\int_0^tF(t')\,dt'$, giving $\hat H'(t)=-J\big(e^{i\mu(t)}\hat S+\mathrm{h.c.}\big)$ with $\hat S=\sum_n\ket{n+1}\bra{n}$ and periodic boundary conditions. The transformation is diagonal in the site basis, so it commutes with $\ket 0 \bra 0$, leaving the jump operator unchanged, and does not change any site population. The coherent propagator is $\hat U'(t,0)=\exp\!\big[iJ\big(Z\hat S+Z^*\hat S^\dagger\big)\big]$ with $Z(t)=\int_0^te^{i\mu(t')}dt'$. At DL $Z(T)=0$ for both drives, so $\hat U'(T,0)=\hat{\mathbf 1}$ exactly.

In the interaction picture, $\hat\rho_I(t)=\hat U'^\dagger(t,0)\,\hat\rho'(t)\,\hat U'(t,0)$, only the dissipator remains,
\begin{equation}
\frac{d\hat\rho_I}{dt}=\gamma\Big(\hat\Pi\hat\rho_I\hat\Pi-\tfrac12\{\hat\Pi,\hat\rho_I\}\Big),\qquad \hat\Pi(t)=\ket{\psi(t)}\bra{\psi(t)},
\label{eq:rhoI}
\end{equation}
where $\ket{\psi(t)}=\hat U'^\dagger(t,0)\ket{0}$ is known in closed form, $\braket{n|\psi(t)}=(-i)^{n}e^{in\theta}J_n(2J|Z|)$ with $\theta=\arg Z$. On the ring there are also contributions from $n\pm L, n\pm2L,\dots$, which we ignore when below $10^{-74}$. Since $\hat U'(T,0)=\hat{\mathbf 1}$, the one-period map of Eq.~\eqref{eq:rhoI} is $\mathcal P$. This frame treats the coherent motion exactly; integrating it numerically instead would leave errors in every element of $\mathcal P$ far larger than the slowest decay rates.

We construct $\mathcal P$ column by column. Starting from an element of the operator basis, $\hat\rho_I(0)=\ket{a}\bra{b}$, we integrate Eq.~\eqref{eq:rhoI} over one period with $N=400$ fourth-order Runge-Kutta steps. This gives one column of $\mathcal P$, and repeating it for all $L^2$ basis elements gives the full $\mathcal P$.

We diagonalize the $L^2\times L^2$ matrix $\mathcal P$, write its eigenvalues as $1+\lambda_j$, expand $\hat\rho(0)=\ket{0}\bra{0}$ in its right eigenvectors $\hat R_j$, and evaluate
\begin{equation}
\hat\rho(mT)=\sum_j c_j\,e^{m\ln(1+\lambda_j)}\hat R_j
\end{equation}
in 64-digit arithmetic, since the $\lambda_j$ can be as small as $10^{-50}$.
We verified that up to $10^{50}T$, $\mathrm{Tr}\,\hat\rho=1$ to $10^{-20}$ and all populations are nonnegative. At $10^{50}T$ the density on the site opposite the detector is $4\times10^{-10}$, so the ring acts as an infinite lattice over the times shown.

\textit{Appendix B: Localized no-click wave packet}|Consider a particle localized at distance $d$ from the monitored site at time $s$. As in Appendix A, its coherent propagator is $\hat U'(t,s)=\exp\!\big[iJ\big(Z\hat S+Z^*\hat S^\dagger\big)\big]$ with $Z(t,s)=\int_s^te^{i\mu(t')}dt'$, and its weight at the monitored site is
\begin{equation}
|\bra{0}\hat U'(t,s)\ket{d}|^2=J_d^2\big(2J|Z(t,s)|\big).
\end{equation}
Averaging over a period, this gives
\begin{equation}
p(d)=\frac1T\int_s^{s+T}J_d^2\big(2J|Z(t,s)|\big)\,dt .
\end{equation}
At DL $Z(s+T,s)=0$, so $Z(t,s)$ is periodic in $t$ and bounded by $Z_s=\max_t|Z(t,s)|$.
For $d\gg(JZ_s)^2$ the Bessel's function can be approximated as $J_d(x)\simeq(x/2)^d/d!$, so
\begin{equation}
p(d)\simeq\frac{1}{(d!)^2}\,\frac1T\int_s^{s+T}\big(J|Z(t,s)|\big)^{2d}dt\simeq\frac{c}{\sqrt d}\,\frac{(JZ_s)^{2d}}{(d!)^2},
\end{equation}
where the last step evaluates the integral near the maximum of $|Z|$ (Laplace's method) and $c$ depends on the curvature there. Hence $p(d)\propto1/(d!)^2$ up to factors that grow only exponentially with $d$, and $\ln p(d)\simeq-2d\ln d$. Since $|\bra{0}\hat U'\ket{d}|=|\bra{d}\hat U'\ket{0}|$, a particle starting at the monitored site reaches distance $d$ with the same average probability.

\textit{Appendix C: No-click Floquet propagator}|For the square drive the Hamiltonian is static within each half period, $\hat H_\pm=-J\sum_n\big(\ket{n}\bra{n+1}+\mathrm{h.c.}\big)\pm\Delta\hat X$. Its eigenstates are the Wannier--Stark states \cite{Wannier1960},
\begin{equation}
\hat H_\pm\ket{m,\pm}=\pm m\Delta\ket{m,\pm},\quad \braket{n|m,\pm}=J_{n-m}(\pm x),
\end{equation}
with $x = 2J/\Delta$. At DL, $\Delta T/2=2\pi n$, so $e^{-i\hat H_+T/2}=\hat{\mathbf 1}$ and
\begin{equation}
\hat U(t,0)=
\begin{cases}
e^{-i\hat H_+t}, & 0\le t<T/2,\\
e^{-i\hat H_-(t-T/2)}, & T/2\le t<T.
\end{cases}
\end{equation}
In the first half period,
\begin{align}
\hat U \nonumber & ^\dagger(t,0)  \ket0\bra0\hat U(t,0)\\ &=\sum_{m,m'}e^{i(m-m')\Delta t}\,\braket{m,+|0}\braket{0|m',+}\,\ket{m,+}\bra{m',+}.
\end{align}
Since $\Delta = 4 \pi n/T$, the average of $e^{i(m-m')\Delta t}$ over $[0,T/2]$ is $\delta_{mm'}$. With $|\braket{0|m,\pm}|^2=J_m^2(x)$, the first half period contributes $\frac12\sum_mJ_m^2(x)\ket{m,+}\bra{m,+}$ to $\bar{\hat\rho}$, the factor $\frac12$ being the fraction of the period it occupies. The second half period gives the same with $+\to-$, which yields Eq.~\eqref{eq:Ueff_square}.

\textit{Appendix D: No-click Floquet eigenmodes}|Using $\braket{n|m,\pm}=J_{n-m}(\pm x)$ in Eq.~\eqref{eq:Ueff_square}, the matrix elements in the site basis are
\begin{equation}
\bra j\bar{\hat\rho}\ket k=\frac{1+(-1)^{j+k}}{2}\sum_mJ_m^2(x)J_{j-m}(x)J_{k-m}(x).
\label{eq:rho_sites}
\end{equation}
For $x=2J/\Delta\ll1$, $J_{ n}(x)\simeq\text{sgn}(n)^n(x/2)^{|n|}/(|n|)!$, so the elements scale as $(x/2)^{|j|+|k|}$. We construct the eigenstates hierarchically, from the largest eigenvalue down. The matrix is dominated by $\bra0\bar{\hat\rho}\ket0\simeq1$, which gives the largest eigenvalue $q_0\simeq1$ with eigenmode $\ket{\chi_0}\simeq\ket0$. In the space orthogonal to it, the dominant elements are $\bra{\pm1}\bar{\hat\rho}\ket{\pm1}$, and in the basis $\{\ket1,\ket{-1}\}$,
\begin{equation}
\bar{\hat\rho}_1\simeq\frac{x^2}{4}\begin{pmatrix}2&-1\\-1&2\end{pmatrix},
\label{eq:rho_1}
\end{equation}
with eigenstates $(\ket1\pm\ket{-1})/\sqrt2$ and eigenvalues $x^2/4$ and $3x^2/4$. Removing this span and repeating shell by shell, after $d$ steps the dominant elements are $\bra{\pm d}\bar{\hat\rho}\ket{\pm d}$. Term $m$ in Eq.~\eqref{eq:rho_sites} is of order $(x/2)^{2|m|+|j-m|+|k-m|}$. For $j=k=d$, this exponent takes its minimum, $2d$, for $0\le m\le d$, so
\begin{equation}
\bra d\bar{\hat\rho}\ket d\simeq\sum_{m=0}^d\frac{(x/2)^{2d}}{[m!(d-m)!]^2}=\binom{2d}{d}\frac{(x/2)^{2d}}{(d!)^2},
\label{eq:rho_dd}
\end{equation}
and likewise for $\bra{-d}\bar{\hat\rho}\ket{-d}$. For $j=-k=d$, it reaches $2d$ only at $m=0$, so
\begin{equation}
\bra d\bar{\hat\rho}\ket{-d}\simeq J_0^2J_dJ_{-d}\simeq(-1)^d\frac{(x/2)^{2d}}{(d!)^2}.
\label{eq:rho_dmd}
\end{equation}
Diagonalizing in the basis $\{\ket d,\ket{-d}\}$ gives the eigenstates $(\ket d\pm\ket{-d})/\sqrt2$ with eigenvalues
\begin{equation}
q_{d,\pm}\simeq\Big[\binom{2d}{d}\pm(-1)^d\Big]\frac{(x/2)^{2d}}{(d!)^2}.
\label{eq:q_d}
\end{equation}
Hence $\Gamma_{d,\pm}=\gamma q_{d,\pm}/2$ follows Eq.~\eqref{eq:spectrum} with a prefactor $\binom{2d}{d}+1\le4^d+1$, which grows at most exponentially with $d$.

Since $\hat H_{\rm eff}(t)$ is periodic, $\hat U_{\rm eff}(T+s,T)=\hat U_{\rm eff}(s,0)$, so $\hat U_{\rm eff}(T+s,s)=\hat U_{\rm eff}(s,0)\,\hat U_{\rm eff}\,\hat U_{\rm eff}^{-1}(s,0)$. The two one-cycle propagators thus have the same eigenvalues, and the eigenstates of $\hat U_{\rm eff}(T+s,s)$ are $\ket{\chi_k^s}=\hat U_{\rm eff}(s,0)\ket{\chi_k}\simeq\hat U(s,0)\ket{\chi_k}$ to leading order in $\gamma$. Since $\hat U(s,0)$ displaces $\ket{\chi_k}$ by at most a few sites, $\ket{\chi_k^s}$ stays localized at the same distance.

\begin{figure}[t]
    \centering
    \includegraphics[width=\linewidth]{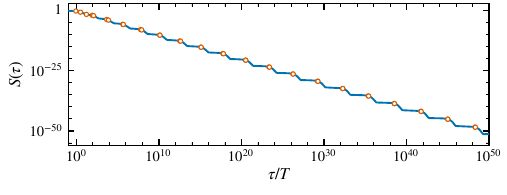}
    \caption{No-click survival probability $S(\tau)$ after a reset to the monitored site at drive phase $s=0$, for the sine drive at DL ($\xi_0=j_{0,1}$, $\omega=2J$, $\gamma=0.5J$, $L=51$). The circles mark $\tau=\tau_k=1/2\Gamma_k$.}
    \label{fig:5}
\end{figure}

A click at phase $s$ resets the particle to $\ket0=\sum_kc_k^s\ket{\chi_k^s}$, so the no-click survival probability is $S(\tau)=\sum_k|c_k^s|^2e^{-2\Gamma_k\tau}$. Since $\tau_{k+1}\gg\tau_k$, $S(\tau)$ is a staircase (Fig.~\ref{fig:5}) dropping at $\tau\simeq\tau_k$. At the step edges, $|c_k^s|^2 \simeq S(\tau_k)\propto1/\tau_k$, so $|c_k^s|^2\tau_k$ is independent of $k$, as required for the flat top.

\textit{Appendix E: Diffusion constant for uniform dephasing}|The coherent propagator of Appendix A is the exponential of a tight-binding Hamiltonian, so it is diagonal in momentum space. Therefore,
\begin{align}
&\langle j_0+\Delta n|\hat U'(t',t)|j_0\rangle=\int_{-\pi}^{\pi}\frac{dk}{2\pi}\,e^{ik\Delta n}e^{iz\cos(k-\theta)}\nonumber\\
&\quad=\sum_m i^mJ_m(z)\,e^{-im\theta}\delta_{m,-\Delta n}=i^{\Delta n}e^{i\Delta n\theta}J_{\Delta n}(z),
\end{align}
with $z=2J|Z|$. Its modulus squared gives Eq.~\eqref{eq:step}, which also holds in the laboratory frame because the frame transformation does not change site populations. The sum rules $\sum_nJ_n^2=1$, $\sum_n nJ_n^2=0$ and $\sum_n n^2J_n^2(x)=x^2/2$ give a normalized, zero-mean step distribution with $\langle\Delta n^2\rangle=2J^2|Z|^2$.

Expanding the periodic function $e^{i\mu(t)}=\sum_mc_me^{im\omega t}$ in $Z(s+\tau,s)=\int_s^{s+\tau}e^{i\mu(t)}dt$ and writing $t=s+u$,
\begin{equation}
Z(s+\tau,s)=\sum_mc_me^{im\omega s}\int_0^\tau e^{im\omega u}du .
\end{equation}
Clicks occur at the constant rate $\gamma$, so the phase $s$ at which a click occurs is uniformly distributed on $[0,T)$. Since $T^{-1}\int_0^Te^{i(m-m')\omega s}ds=\delta_{mm'}$, the average over $s$ removes all cross terms,
\begin{equation}
\text{avg}_s(|Z|^2)=|c_0|^2\tau^2+\sum_{m\neq0}|c_m|^2\,\frac{2(1-\cos m\omega\tau)}{m^2\omega^2}.
\end{equation}
Under uniform dephasing $\hat H_{\rm eff}=\hat H-\tfrac i2\gamma\hat{\mathbf 1}$, so $d\|\psi\|^2/dt=-\gamma\|\psi\|^2$ and the survival probability is $S(\tau)=\|\psi(\tau)\|^2=e^{-\gamma\tau}$ for every state and every starting phase. The time $\tau$ between two clicks is therefore independent of $s$, with density $p(\tau)=-dS/d\tau=\gamma e^{-\gamma\tau}$. Using $\int_0^\infty\gamma e^{-\gamma\tau}\tau^2d\tau=2/\gamma^2$ and $\int_0^\infty\gamma e^{-\gamma\tau}\cos m\omega\tau\,d\tau=\gamma^2/(\gamma^2+m^2\omega^2)$, the average over $\tau$ gives
\begin{equation}
\overline{|Z|^2}=2\sum_m\frac{|c_m|^2}{\gamma^2+m^2\omega^2},
\end{equation}
which gives Eq.~\eqref{eq:D_global}.

\textit{Appendix F: Recovering spread for statically localized Hamiltonians}|Consider a static Hamiltonian with nondegenerate localized eigenstates, $\hat H\ket{k}=E_k\ket{k}$, monitored at site $0$. The no-click evolution is generated by $\hat H_{\rm eff}=\hat H-\tfrac i2\gamma\ket0\bra0$. To first order in $\gamma$, its eigenvalues and eigenstates are
\begin{align}
&\mathcal E_k=E_k-\frac{i\gamma}{2}|\braket{0|k}|^2\equiv E_k-i\Gamma_k,\\
&\ket{\chi_k}=\ket{k}-\frac{i\gamma}{2}\sum_{k'\neq k}\frac{\braket{k'|0}\braket{0|k}}{E_k-E_{k'}}\ket{k'}.
\end{align}
The eigenstate correction is small when $\tfrac\gamma2|\braket{k'|0}\braket{0|k}|\ll|E_k-E_{k'}|$, so $\ket{\chi_k}\simeq\ket{k}$. Hence, our formalism reduces to the eigenstate picture: the no-click modes are the localized eigenstates themselves, and their decay rates $\Gamma_k=\frac\gamma2|\braket{0|k}|^2$ measure how strongly each eigenstate is localized away from the monitored site. Since $\hat H$ is static, every click puts the weight $|\braket{k|0}|^2=2\Gamma_k/\gamma$ in mode $k$, and the rest of the argument follows as in the main text.

For the Stark ladder, $\hat H=-J\sum_n\big(\ket{n}\bra{n+1}+\mathrm{h.c.}\big)+\Delta\hat X$, the eigenstates are the Wannier-Stark states $\ket{m,+}$ with $E_m=m\Delta$ and $|\braket{0|m,+}|^2=J_m^2(x)$. The first-order condition holds for $\gamma\ll\Delta$. Each distance $d$ thus carries the pair $\ket{\pm d, +}$ with $\Gamma_d=\frac\gamma2J_d^2(x)\simeq\frac\gamma2(x/2)^{2d}/(d!)^2$ for $d\gg x^2$. This is the same form as Eq.~\eqref{eq:spectrum}, so $\ln\Gamma_d\simeq-2d\ln d$, and the flat-top profile and the spreading law, Eq.~\eqref{eq:spread}, follow.

\end{document}